# Superconductivity above 90 K in pressurized infinite-layer $LaNiO_2$ single crystals

Yunong Wang,[1,||] Lingfeng Xiao,[2,3,||] Lingzhen Wang,[1,||] Jiyong Liu,[4] Feiyu Li,[1,5] Botong Sun,[1] Bowen Yang,[1] Xutang Tao,[1] Guangtao Liu,[2,*] and Junjie Zhang[1,*]

[1]State Key Laboratory of Crystal Materials, Institute of Crystal Materials, Shandong University, Jinan, Shandong 250100, China.

[2]Key Laboratory of Material Simulation Methods and Software of Ministry of Education, College of Physics, Jilin University, Changchun 130012, China.

[3]International Center of Future Science, Jilin University, Changchun 130012, China.

[4]Department of Chemistry, Zhejiang University, Hangzhou 310027, China.

[5]College of Materials Science and Engineering, Qingdao University of Science & Technology, Qingdao 266042, China.

[||]These authors contribute equally: Y. W., L. X., and L.W.

*Email: junjie@sdu.edu.cn (J.Z.) and liuguangtao@jlu.edu.cn. (G.L.)

**Abstract**: Infinite-layer square-planar nickelates have become a family of unconventional high-temperature (high-$T_c$) superconductors[1-5] since the discovery of superconductivity at 15 K in thin films of $Nd_{0.8}Sr_{0.2}NiO_2$[1] and near 40 K in hole-doped $SmNiO_2$ thin films.[2] However, no superconductivity has been reported in bulk polycrystalline powders[6,7] or single crystals[8] of infinite-layer nickelates, imposing substantial constraints on the study of high-$T_c$ superconductivity with diverse techniques. Here, we report superconductivity onset above 90 K (zero resistance at 28 K) in infinite-layer $LaNiO_2$ single crystals under high pressure. $LaNiO_2$ single crystals were synthesized through topotactic reduction of $LaNiO_{3-\delta}$ single crystals, which were grown using flux method at ambient pressure. Energy dispersive spectroscopy (EDS) and Raman spectroscopy evidence high homogeneity in composition near the surface of the $LaNiO_2$ crystals, and single crystal X-ray diffraction measurements revealed three major domains in a single crystal. Transport and magnetic measurements at ambient pressure revealed a metallic behavior above 50 K and an insulating spin-glass ground state. Superconductivity emerges at 20.8 GPa and the superconducting transition onset temperature increases up to 96 K at 56.9 GPa, comparable to the record of pressurized Ruddlesden-Popper nickelates[9]. Notably, no saturation in superconducting transition temperature has been achieved. Our findings not only establish infinite-layer bulk single crystals as an unprecedented materials platform for investigating high-$T_c$ superconductivity in nickelates, but also offer a potential for achieving higher superconducting transition temperatures.

# Introduction

The mechanism of high-temperature (high-$T_c$) superconductivity in cuprates remains elusive due to the rich phase diagram which consists of multiple phases including *d*-wave superconductivity, strange metal, pseudogap and antiferromagnetic insulator, and intertwined orders such as charge and spin density waves[10]. The active ion in high-$T_c$ superconducting cuprates is $Cu^{2+}$ with a $3d^9$ electron configuration. Non-copper layered transition metal oxides with $3d^9$, in particular low-valence layered nickelates[11-14], have been long sought for high-$T_c$ superconductivity[15]. Several key features of high-$T_c$ cuprates, including low spin and large orbital polarization, have been revealed in the trilayer square-planar nickelate $Pr_4Ni_3O_8$, indicating that $Pr_4Ni_3O_8$ is a close analogue of hole-overdoped cuprate[13]. Electron doping of the trilayer square-planar nickelate represents a possible route to explore ambient-pressure superconductivity[13,16].

An alternative strategy is to hole dope the parent phase of $RNiO_2$ (R=La, Pr, Nd), which is isostructural to infinite-layer copper oxides. Indeed, a breakthrough occurred in 2019, when Li *et al.* reported superconductivity in the infinite-layer $Nd_{0.8}Sr_{0.2}NiO_2$ thin films[1]. This discovery opens a door to a family of square-planar nickelate superconductors, including $R_{1-x}A_xNiO_2$ thin films with different rare earth elements (R= La, Pr, Nd, Sm) and different hole doping elements (A= Sr, Ca, Eu and co-doping)[2,17-20], and multilayer square-planar thin films[21,22]. Applying high pressure has proven to be an effective strategy to enhance $T_c$ in square-planar nickelate thin films[23]. The $T_c$ of $Nd_{0.85}Sr_{0.15}NiO_2$ freestanding membranes has been increased from ~20 K at ambient pressure to 74.2 K at 91.5 GPa without saturation[24]. Later, superconductivity in a freestanding $La_{0.8}Sr_{0.2}NiO_2$ membrane was increased from 16 K at ambient pressure to 74.5 K at 146 GPa, and then gradually decreased to 57.4 K at 210 GPa[25]. Whether the $T_c$ of square-planar nickelates can exceed the boiling point of liquid nitrogen remains an open question. More recently, single crystals of multi-layer nickelates have been reported to show superconductivity up to 18 K at ambient pressure[26-28]. The family of nickelate superconductors was significantly extended by the discovery of near 80 K superconductivity in the Ruddlesden-Popper bilayer single crystals under high pressure[29,30]. By substituting partial La with Pr, the integrity of bilayer structure was significantly improved and bulk superconductivity was achieved[31]. Moreover, bulk superconductivity with $T_c$ = 96 K was achieved by introducing chemical pressure, providing an effective strategy for further enhancing $T_c$ in nickelates[9]. High-$T_c$ superconductivity was also discovered in the trilayer analogues[32-35] and hybrid Ruddlesden-Popper nickelates[36-41] under high pressure. Furthermore, by utilizing compressive strain to mimic the structure of the superconducting state under high pressure, thin films of the Ruddlesden-Popper nickelates were successfully fabricated and they exhibit ambient-pressure superconductivity up to 63 K[42-44]. To date, layered nickelates have become the second family of unconventional high-temperature superconductors with $T_c$ above the boiling point of liquid nitrogen[3-5].

Among the family of nickelate superconductors, however, no bulk single crystals or polycrystalline powders of infinite-layer square-planar nickelates have been reported to show superconductivity[6-8]. Possible reasons include low doping level[8] and/or limited crystallinity such as Ni deficiency[6]. This limitation prevents us from determining whether nickelate superconductivity is intrinsic to the square-planar infinite-layer nickelates, a fundamental question that thin-film studies alone cannot address. With these motivations, we focus on synthesis of high-quality single crystals of infinite-layer $LaNiO_2$ and investigation of its physical properties at ambient pressure and high pressures.

# Results and Discussion

## Materials synthesis

$LaNiO_2$ crystals were synthesized through two steps: (1) $LaNiO_{3-\delta}$ single crystals were successfully grown using flux method at ambient pressure, overcoming the high-pressure growth conditions previously required for $LaNiO_{3-\delta}$ crystal growth[14]. **Extended Data Fig. 1** shows the morphology and characterization of as-grown $LaNiO_{3-\delta}$ single crystals, evidencing homogeneous composition and high crystal quality. (2) $LaNiO_{3-\delta}$ single crystals were topotactic reduced to $LaNiO_2$ using the solid reducing agent $LiAlH_4$. During the reaction, $H_2$ gas produced by the thermal decomposition of $LiAlH_4$ deintercalated the apical oxygen of the Ni-O octahedra, resulting in $LaNiO_2$ with infinite-layer square-planar structure (**Figure 1a**). **Figure 1b** shows the Rietveld refinement for powder X-ray diffraction data collected on pulverized single crystals of $LaNiO_2$. The refinement converged to $R_{wp} = 4.69\%$, $R_p = 3.26\%$, and GOF = 1.87. The obtained lattice parameters of $LaNiO_2$ are $a = b = 3.96258(10)$ Å and $c = 3.36198(9)$ Å, consistent with previous reports[45,46]. The tiny LaOCl impurity originates from the flux growth of the $LaNiO_{3-\delta}$ precursor, and the trace Ni impurity indicates a slight over-reduction.

## Crystal quality

**Figure 1c** presents a typical scanning electron microscopy (SEM) image of a $LaNiO_2$ single crystal (Crystal #1). EDS and Raman spectroscopy were performed to characterize the homogeneity of Crystal #1 near the surface. The molar ratios of La:Ni measured at 20 different regions are all approximately 1:1 (**Figure 1d**). Furthermore, the Raman spectra of Crystal #1 at various positions are identical and consistent with those of the pure phase $LaNiO_2$ polycrystalline powders (**Figure 1e**). The sharper Raman peaks observed for the single crystal compared with the powder sample demonstrate an improved crystallinity. These results indicate a high compositional homogeneity near the surface of the whole $LaNiO_2$ single crystal. In order to evaluate crystal quality of $LaNiO_2$ single crystals, X-ray diffraction measurements were performed on Crystal #2 at room temperature and ambient pressure. **Figures 1f,g** display the $(hk0)$ and $(0kl)$ planes reconstructed from single crystal X-ray diffraction data (1535 frames) collected at room temperature. The observation of discrete reflections, instead of a series of powder rings, demonstrates that the removal of oxygen atoms in $LaNiO_3$ during topotactic reduction is not completely random. Notably, $(hk0)$ and $(0kl)$ planes look identical, and exhibit pronounced streaking and splitting, suggesting there exist multiple domains in this crystal. Indeed, three main domains are found in Crystal #2, evidenced by two additional peaks located around (110), one along $h$ direction and the other along $k$ direction (**Figure 1f**). Using three domains, almost all reflections were indexed and accounted for. Lattice parameters of $a = 3.960(5)$ Å and $b = 3.366(4)$ Å were obtained, consistent with our Rietveld refinement on powder X-ray diffraction data (**Materials synthesis**). The existence of three main domains in $LaNiO_2$ single crystals can be understood due to the high symmetry (*R*-3*c*) of its parent compound. Similar phenomena were previously reported in $LaNiO_2$ single crystals[8].

## Transport and magnetic properties at ambient pressure

**Figure 2a** shows the temperature dependence of the electrical resistance for a $LaNiO_2$ single crystal (Crystal #3). A metallic behavior at high temperatures and an upturn below ~50 K is observed, consistent with previous report[8]. In sharp contrast, the $LaNiO_2$ polycrystalline powders exhibit a semiconducting behavior in the whole temperature range (**Extended Data Figure 2 and Ref. 46**). This indicates that single crystals, although consisting of multiple domains, show significantly improved crystal quality than that of powders. **Figures 2b,c** present the temperature-dependent magnetic susceptibility and field-dependent magnetization of pulverized $LaNiO_2$ single crystals. The bifurcation between the zero-field-cooled warming and field-cooled cooling curves at low temperatures, the shift of the AC susceptibility peak toward higher temperatures with the increase of frequency, and the weak magnetic hysteresis in the magnetization curves at low temperatures, demonstrate a spin glass behavior at low temperatures.

Moreover, the residual weak hysteresis and the saturation trend observed in the room temperature magnetization curve indicate the presence of trace ferromagnetic Ni impurities in the sample[45,46].

## Zero resistance under high pressure

Superconductivity was observed in $LaNiO_2$ single crystals under high pressure. A diamond anvil cell (DAC) was used with helium as the pressure transmitting medium (PTM) to ensure optimal hydrostatic conditions inside the DAC. **Extended Data Figures 3a,b** show the temperature dependent resistance of Crystal #4 at 20.8 and 22.7 GPa. The low-temperature upturn previously observed at ambient pressure has been completely suppressed, and apparent drops in resistance begin to appear at 18 and 21 K, respectively, signaling a superconducting transition. **Figures 3a,b** show the temperature-dependent resistance of Crystal #5 over the pressure range of 22.7-56.9 GPa. All curves exhibit clear resistance drops, and zero resistance emerges starting from 39.4 GPa (**Extended Data Figure 3**). With the increase of pressure, both the $T_c^{onset}$ and $T_c^{zero}$ of Crystal #5 increase. The highest $T_c^{onset}$ is 96 K and the zero-resistance temperature $T_c^{zero}$ is 28 K at 56.9 GPa (**Figures 3b insets**). Interestingly, no saturation has been observed at the highest pressure we have reached. **Figure 3c** shows the magnetic field response of superconductivity in Crystal #5 at 56.7 GPa under magnetic fields of 0-5 T (For other pressures see **Extended Data Figure 4**). As the field increases, the resistance drop and zero-resistance state are gradually suppressed. Indeed, a magnetic field of 1 T is sufficient to eliminate the zero-resistance phenomena. To verify the reproducibility of superconductivity, high-pressure electrical transport measurements (36.2-52.2 GPa) and field effect measurements (0-7 T) were performed on Crystal #6, as shown in **Figures 3d,e**. The observation of zero resistance shown in the inset of **Figure 3d** and the suppression of the transition with increasing magnetic fields in **Figure 3e** confirm the emergence of high-temperature superconductivity in Crystal #6.

## High-pressure crystal structure at room temperature

To understand the crystal structures under high pressure, we performed synchrotron X-ray powder diffraction measurements on pulverized $LaNiO_2$ crystals at room temperature using Ne as PTM. **Figure 4a** shows the diffraction patterns in the pressure range of 9.5-45.5 GPa. A tiny amount of $La_2O_3$ in the patterns indicates slight over reduction, while the appearance of Ne peaks indicates that PTM entered the sample environment/porosity. No additional peaks or peak splitting are observed, suggesting that $LaNiO_2$ maintains $P4/mmm$ structure up to 45.5 GPa. **Figures 4b-d** present zoom-in regions of diffraction peaks in the $Q$ range of 1.5-1.8 $Å^{-1}$, 2.2-2.8 $Å^{-1}$, and 4.0-4.43 $Å^{-1}$, respectively. With increasing pressure, the diffraction peaks corresponding to the (100), (110), (101), and (211) of $LaNiO_2$ shift toward higher angles, indicating a decrease in lattice parameters. **Figures 4e-g** show the lattice parameters as a function of pressure extracted from LeBail fit (**Extended Data Figure 5**). Both $a$ and $c$ decrease monotonically under pressure. The compression is nearly isotropic along $c$ axis and $ab$ plane, in sharp contrast to that of freestanding membranes[24]. The pressure-dependent unit cell volumes of $LaNiO_2$ were fitted using the third-order Birch-Murnaghan[47,48] equation (**Figure 4g**). An equilibrium volume at zero pressure was obtained to be 52.07 $Å^3$, which is close to the ambient-pressure unit cell volume, demonstrating the reliability of the fitting. The obtained bulk modulus $K_0$ = 178.66 GPa is much larger than those of $La_4Ni_3O_8$[49] and $La_4Ni_3O_{10}$[32].

## Phase diagram

**Figure 5** presents the phase diagram of $LaNiO_2$ as a function of pressure and temperature by summarizing transport and structural data from multiple samples. The data of freestanding membranes of $Nd_{0.85}Sr_{0.15}NiO_2$[24] and $La_{0.8}Sr_{0.2}NiO_2$[25], bulk $La_2SmNi_2O_7$[9] and $La_{1.57}Sm_{1.43}Ni_2O_7$[9], and bulk $HgBa_2Ca_2Cu_3O_{8+\delta}$[50] are added for comparison. An insulating and spin-glass ground state is observed at ambient pressure. Such an insulating ground state was suppressed with the increase of pressure, and superconductivity emerges at 20.8 GPa. The superconducting onset temperature increases from 18 K at 20.8 GPa to 96 K ($T_c^{zero}$ = 28 K) at 56.9 GPa with an approximately linear rate of ~2 K/GPa, which is much larger than those of thin films and freestanding membranes[23-25]. Such a high increasing rate in $T_c^{onset}$ in pressurized bulk infinite-layer materials may be due to the nearly isotropic compression of in-plane and out-of-plane lattice, compared with out-of-plane dominant compression in freestanding membranes[24]. More importantly, no saturation in $T_c^{onset}$ has been reached up to 56.9 GPa, suggesting a great potential for further enhancing $T_c$ at higher pressures.

## Conclusion

We successfully synthesized high-quality infinite-layer $LaNiO_2$ single crystals, and for the first time, we report superconductivity onset temperatures above the boiling point of liquid nitrogen in bulk infinite-layer samples. Superconductivity emerges at 20.8 GPa and $T_c^{onset}$ increases as a function of pressure, and it reaches 96 K with a zero-resistance temperature of 28 K at 56.9 GPa. Such a high $T_c^{onset}$ is comparable to the highest value of pressurized bilayer Ruddlesden-Popper nickelates[9]. More importantly, no saturation in $T_c$ has been achieved. These results provide an unprecedented bulk materials platform for understanding the mechanism of high-temperature superconductivity in nickelates, and will motivate more efforts to further enhance the superconducting transition temperature of the infinite-layer nickelate superconductors.

## Methods.

**Single crystal growth of $LaNiO_{3-\delta}$.** $La_2O_3$ (Sigma-Aldrich, 99.99%) and NiO (Alfa Aesar, 99.99%) were baked at 1000 °C for 24 h prior to use. $La_2O_3$ and NiO were weighed (molar ratio La:Ni= 1:1), mixed with flux NaCl-KCl (mass ratio $La_4Ni_3O_{10}$: NaCl: KCl=1: 14: 16) and ground in an agate mortar. Then the mixture was loaded into an $Al_2O_3$ crucible and placed into a muffle furnace. The mixture was heated from room temperature to 980 °C in 6 h, held at 980 °C for 24h, and then cooled to 910 °C for 7 days. Black single crystals were obtained by washing the remaining flux using water.

**Topotactic reduction.** In topotactic reduction, the solid reducing agent ($LiAlH_4$) was physically separated from the target material, and the process relied primarily on the thermal decomposition of $LiAlH_4$ under vacuum to release pure hydrogen gas, which subsequently participated in the reduction of the target material. Specifically, 0.1 g of $LaNiO_{3-\delta}$ crystals and 0.25 g of $LiAlH_4$ (Energy Chemical, 97%) were loaded into a corundum crucible and were physically separated from each other using aluminum foil in a glove box. The crucible was then transferred promptly to the reduction apparatus, and the system was evacuated to $10^{-5}$ Pa at room temperature and maintained under static vacuum at room temperature for drying. The temperature was then increased from room temperature to 310 °C at a rate of 1.6 °C/min, held at 310 °C for 72 h, and cooled to room temperature at 1.6 °C/min. After reduction, $LaNiO_2$ crystals were obtained.

**Powder X-ray diffraction.** A Bruker AXS D2 Phaser X-ray powder diffractometer was used to check the phase purity. Data were collected at room temperature using Cu $K_\alpha$ radiation ($\lambda = 1.5418$ Å) in the $2\theta$ range of 10- 90° with a scan step size of 0.01° and a scan time of 0.48 s per step. TOPAS 6 was used for Rietveld refinement. Refined parameters include the background (Chebyshev function, order 5), sample displacement, lattice parameters, grain size, and strain.

**Single-crystal X-ray diffraction (SCXRD).** SC-XRD data were collected at room temperature with a Bruker D8 Venture diffractometer with Mo Kα ($\lambda = 0.71073$ Å) for cell determination and subsequent data collection. Data reduction and synthesis of precession images were performed using APEX5 software[51].

**Scanning Electron Microscopy.** The morphology of the as-prepared crystals was examined by using a scanning electron microscope. The SEM images were obtained by a Gemini SEM-500 microscope with incident electrons of 12 kV.

**Energy Dispersive Spectroscopy.** The X-ray spectrometer OXFORD ultim max was used for the qualitative and quantitative analyses of the as-prepared crystals. To ensure the crystals can be recovered after measurement, the crystals were placed on a silicon wafer, ethanol was dropped onto the wafer, and the sample was dried prior to testing.

**Raman Spectroscopy.** The Raman spectra were acquired using a LabRAM Odyssey Raman microscope (Horiba Ltd.) equipped with a 633/532 nm laser as the excitation source. The silicon wafer carrying the crystals was placed under the Raman microscope, and the measurement was performed after focusing on the target phase. The laser intensity was set to 10% for the measurement.

**In-situ high-pressure resistance measurements.** High-pressure resistance measurements were performed using the four-probe method, with a Keithley 6221 current source providing a maximum output current of 0.1 A. The resistance of $LaNiO_2$ single crystals was measured at pressures up to 56.9 GPa using a diamond anvil cell (DAC). The sample was loaded into the sample chamber of a pre-indented rhenium gasket insulated with cubic boron nitride (cBN), with helium serving as the pressure-transmitting medium (PTM). The gasket was positioned between two diamond anvils with culets 200 μm in diameter. Four Au electrodes were manually attached to the surface of one diamond anvil, and electrical contact was established through mechanical contact between the sample and the Au electrodes. Pt foils attached to the sidewall of the anvil, and enameled copper wires were used to extend the Au electrodes, connecting them to the external equipment. In this work, data on warming processes were collected. Typically, the chamber pressure increased after the cooling cycle, and we chose the pressure after the cooling cycle to represent the entire process. DACs were used for electronic transport measurements under an external magnetic field up to 7 T.

**In-situ high-pressure powder X-ray diffraction measurements.** To ensure the sample experienced near-optimal hydrostatic pressure conditions, these measurements were performed using neon as the PTM. A tiny ruby ball was positioned adjacent to the sample to serve as internal pressure references. Room-temperature high-pressure Powder X-ray Diffraction (PXRD) patterns were obtained at BL15U1 ($\lambda$ = 0.6199 Å) at the Shanghai Synchrotron Radiation Facility with a focused monochromatic X-ray beam. A Mar165 CCD detector was used to collect the angle-dispersive XRD data. The sample-to-detector distance and other geometric parameters were calibrated using a $CeO_2$ standard. The obtained powder diffraction patterns were primarily processed and integrated using Dioptas[52] software. The full profile analysis of the diffraction patterns and the LeBail refinements were done using GSAS-II[53].

**Data availability.** The data supporting the findings of this study are available from the corresponding authors upon request.

**Acknowledgements.** The work was supported by the Natural Science Foundation of Shandong Province, China (Grant No. ZR2026ZD32), and the National Natural Science Foundation of China (Grants Nos. 12374457, 12474010 and 12074219).

**Author contributions.** J.Z. and X.T. conceived the project. J.Z. and G.L. coordinated the experiments. L.W. grew single crystals of $LaNiO_{3-\delta}$ at ambient pressure using flux method with the help of F.L., J.Y. and J.C. Y.W. performed topotactic reduction, X-ray powder diffraction, resistivity, and magnetic susceptibility at ambient pressure with the help of J.Z. L.W. and Y.W. carried out EDS and Raman spectroscopy. J.L. collected single-crystal X-ray diffraction data at room temperature. L.X. and G.L. performed transport measurements under high pressure. All authors discussed and analyzed the data. Y.W., L.W. L.X., G.L. and J.Z. wrote the draft with contributions from all co-authors. Y.W., L.X. and L.W. contributed equally.

**Competing interests.** The authors declare no competing interests.

**Supplementary information.** The online version contains supplementary material available at …

**Correspondence and requests for materials** should be addressed to Guangtao Liu or Junjie Zhang.

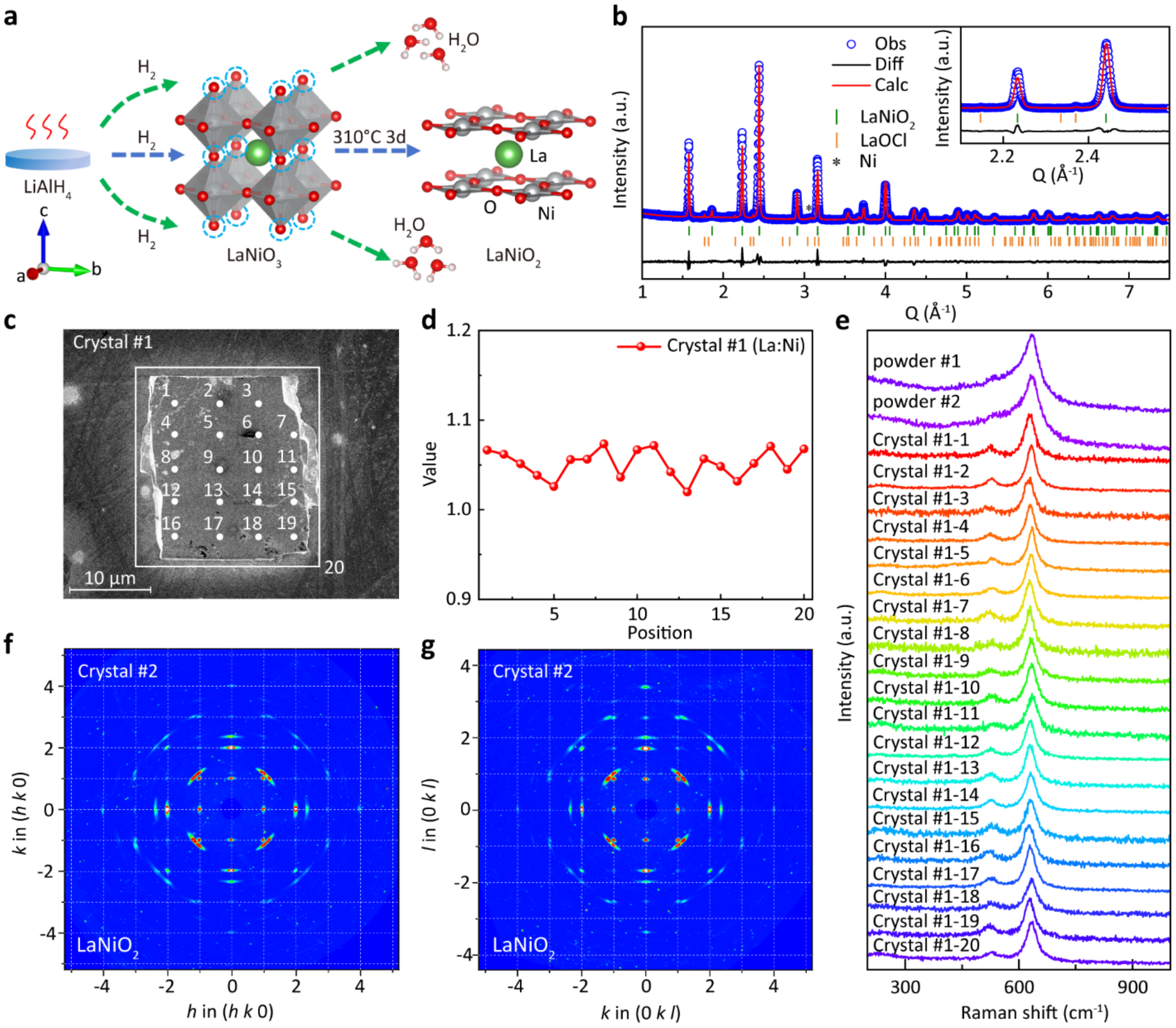

**Figure 1.** Topotactic reduction and characterization of $LaNiO_2$ single crystal. **a.** Topotactic reduction of $LaNiO_3$ to $LaNiO_2$ through hydrogen gas generated by thermal decomposition of $LiAlH_4$. **b.** Rietveld refinements on powder X-ray diffraction data of pulverized single crystals of $LaNiO_2$. The inset shows an enlarged view in the range of $Q$ = 2.1-2.6 $Å^{-1}$. **c.** SEM image of a $LaNiO_2$ single crystal (Crystal #1). The numbers in white indicate the positions where EDS and Raman spectra data were collected. **d.** The molar ratio of La:Ni at various positions across Crystal #1 via EDS. **e.** Raman spectra of Crystal #1 at various positions within the wavenumber range of 200~1000 $cm^{-1}$. **f, g.** ($hk0$) and ($0kl$) planes of a $LaNiO_2$ crystal (crystal #2) reconstructed from single-crystal X-ray diffraction data collected at room temperature.

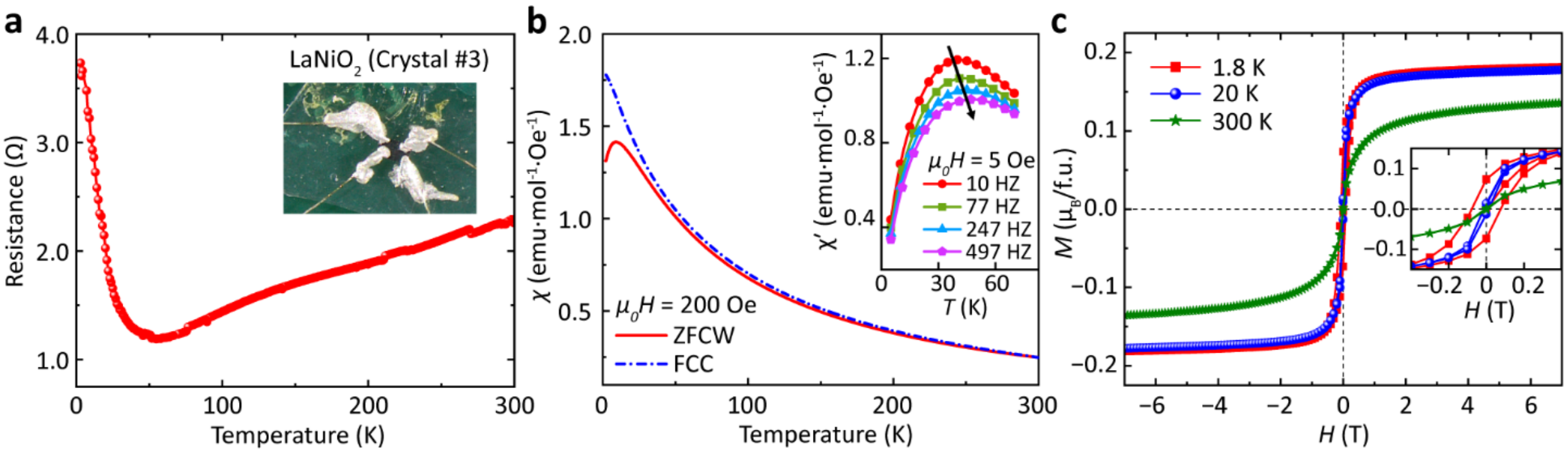

**Figure 2.** Physical properties of $LaNiO_2$ at ambient pressure. **a.** Temperature-dependent resistance of a single crystal of $LaNiO_2$ at ambient pressure. The inset shows the contacts using the Van der Pauw method. **b.** DC magnetic susceptibility of pulverized $LaNiO_2$ single crystals at 200 Oe from 1.8 to 300 K (the zero-field cooling and heating curve ZFCW is a solid line, and the field cooling curve FCC is a dotted line). The inset shows the real part of the AC magnetic susceptibility at 10, 77, 247 and 497 Hz under an external field of 5 Oe, with black arrows indicating the peak shift toward higher temperature. **c.** Magnetization as a function of magnetic field for pulverized $LaNiO_2$ single crystals at 1.8 K (red square), 20 K (blue sphere), and 300 K (green star). The inset is an enlarged view under an external field of -0.3 to 0.3 T.

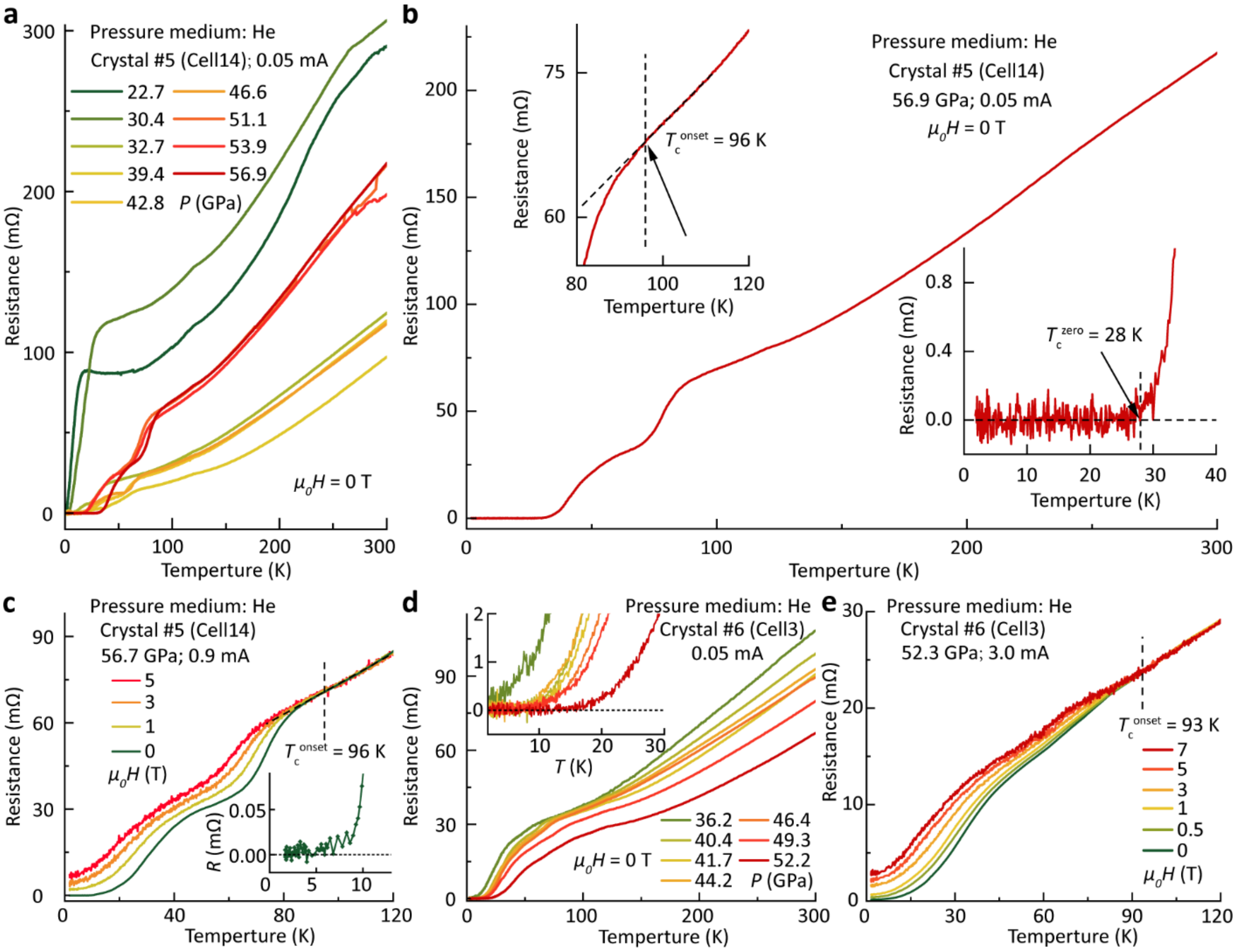

**Figure 3.** High-temperature superconductivity in $LaNiO_2$ single crystals under high pressure. **a.** Temperature dependent resistance of Crystal #5 at pressures from 22.7 to 56.9 GPa in a helium filled DAC (applying current of 0.05 mA). **b.** Temperature dependent resistance of Crystal #5 under a pressure of 56.9 GPa (applying current of 0.05 mA). The upper left and lower right insets show the onset of superconducting transition $T_c^{onset}$ and zero resistance $T_c^{zero}$, respectively. **c.** Field effect on the resistance of Crystal #5 at 56.7 GPa (applying current of 0.9 mA). The inset shows zero resistance at zero field. **d.** Temperature dependent resistance of Crystal #6 at pressures ranging from 36.2 to 52.3 GPa in a helium filled DAC (applying current of 0.05 mA). The inset shows zero resistance at different pressures. **e.** The effect of magnetic field on the resistance of Crystal #6 at 52.3 GPa (applying current of 3.0 mA).

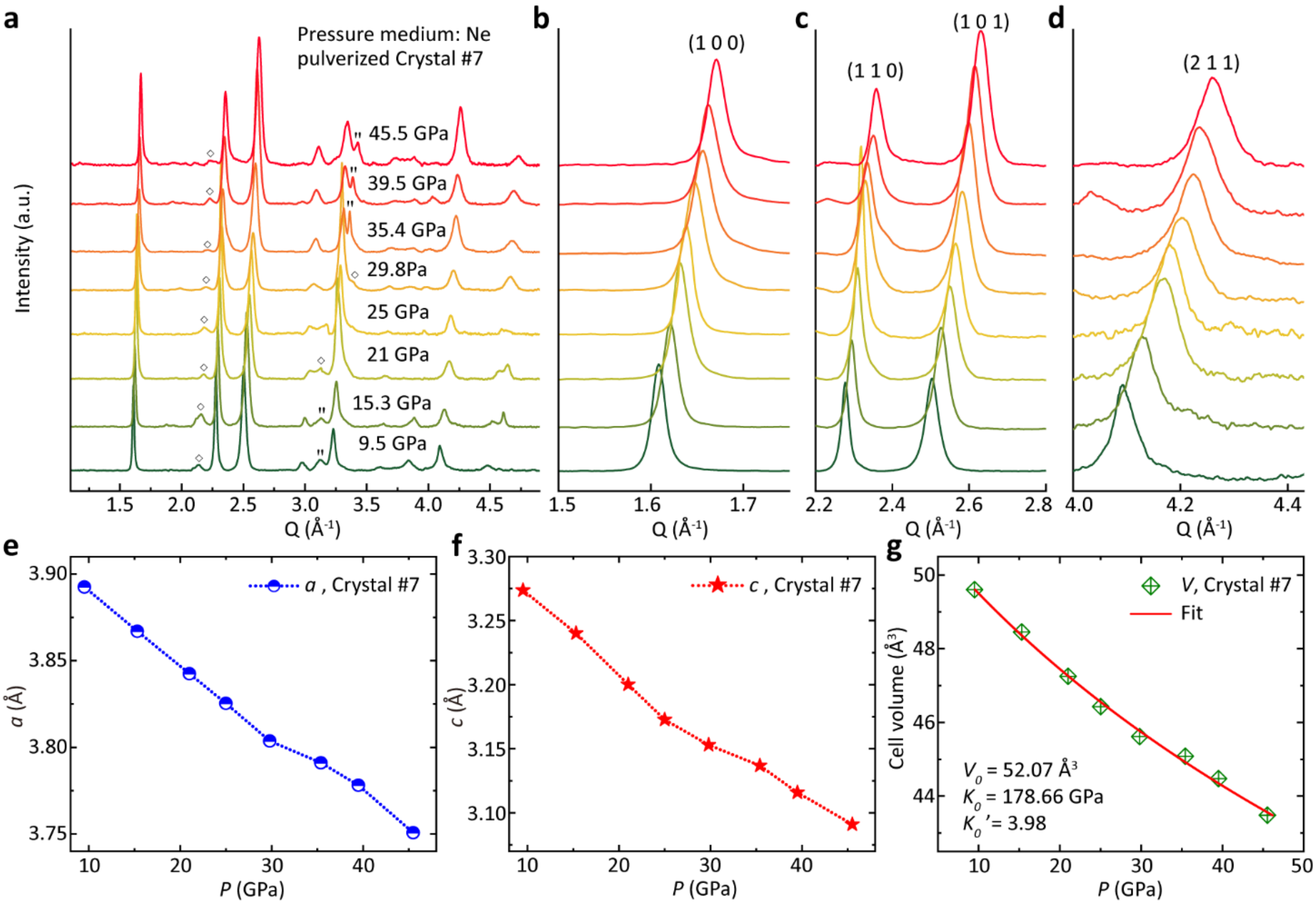

**Figure 4**. Structure of $LaNiO_2$ under high pressure at room temperature. **a.** Synchrotron X-ray powder diffraction of a pulverized $LaNiO_2$ single crystal (crystal #7) under various pressures, using a DAC at room temperature with neon as the pressure-transmitting medium. The range of $Q$ is 1.1-4.9 Å$^{-1}$ ($\lambda$ = 0.6199 Å$^{-1}$). The symbol ◊ indicates $La_2O_3$ and ″ indicates Ne. **b-d.** Enlarged views of peaks in the $Q$ range of 1.5-1.8 Å$^{-1}$, 2.2-2.8 Å$^{-1}$and 4.0-4.43 Å$^{-1}$, respectively. **e-g.** Lattice parameters ($a$, $c$ and $V$) extracted from LeBail fit as a function of pressure. Third-order Birch–Murnaghan equation of state (BM3-EOS) has been applied to fit the pressure dependent cell volume, resulting in $V_0$=52.07 Å$^3$ (the equilibrium volume at zero pressure), $K_0$=178.66 GPa (bulk modulus at zero pressure) and $K_0'$=3.98 (the rate of change of the bulk modulus with pressure).

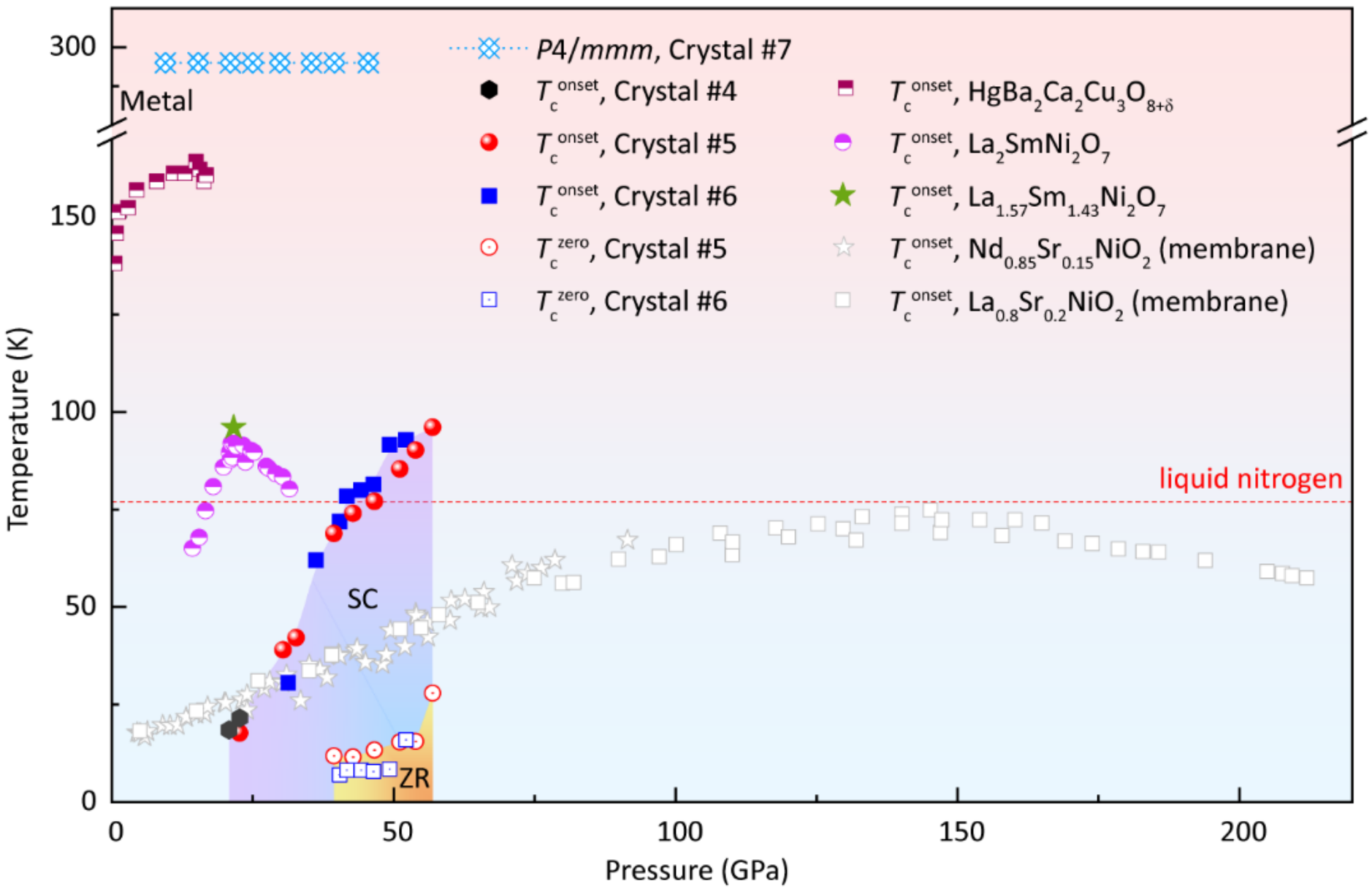

**Figure 5**. Phase diagram of $LaNiO_2$. The black solid hexagon, blue solid square, and red solid sphere represent $T_c^{onset}$ of Crystals #4, #5, and #6 under pressure, respectively. The red hollow circle and blue hollow square represent $T_c^{zero}$ of Crystals #5 and #6 under pressure, respectively. The data of freestanding membranes of $Nd_{0.85}Sr_{0.15}NiO_2$ (grey hollow star)[24] and $La_{0.8}Sr_{0.2}NiO_2$ (grey hollow star)[25], bulk $La_2SmNi_2O_7$ (half purple and half white circle)[9] and $La_{1.57}Sm_{1.43}Ni_2O_7$ (green solid star)[9], and bulk $HgBa_2Ca_2Cu_3O_{8+\delta}$ (half red and half white square)[50] are presented for comparison. SC is short for superconductivity, and ZR represents zero resistance.

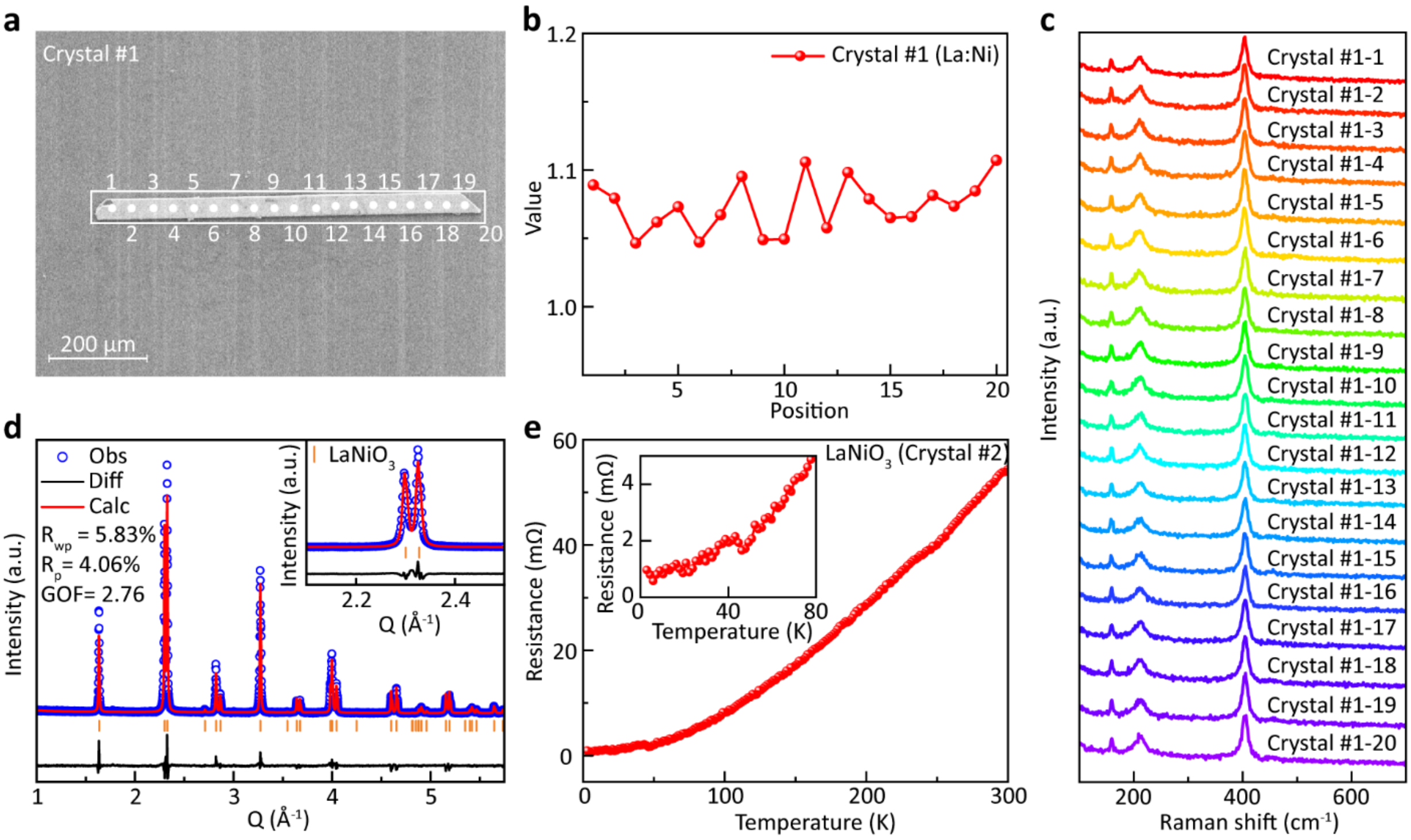

**Extended Data Figure 1**. Topotactic reduction and characterization of $LaNiO_{3-\delta}$ single crystals. **a.** SEM image of a $LaNiO_{3-\delta}$ single crystal (Crystal #1). The numbers in white indicate the positions where EDS and Raman spectra data were collected. **b.** The molar ratio of La:Ni at various positions across Crystal #1 via EDS. **c.** Raman spectra of Crystal #1 at various positions within the wavenumber range of 100~700 $cm^{-1}$. **d.** Rietveld refinements on powder X-ray diffraction data of pulverized single crystals of $LaNiO_{3-\delta}$. The inset shows an enlarged view in the range of $Q$ = 2.1-2.5 $Å^{-1}$. **e.** Temperature-dependent resistance of a single crystal of $LaNiO_{3-\delta}$ at ambient pressure. The insets show the enlarged view at low temperature. The residual resistance ratio (RRR) for $LaNiO_{3-\delta}$ single crystal is estimated to be 56, evidencing a high purity.

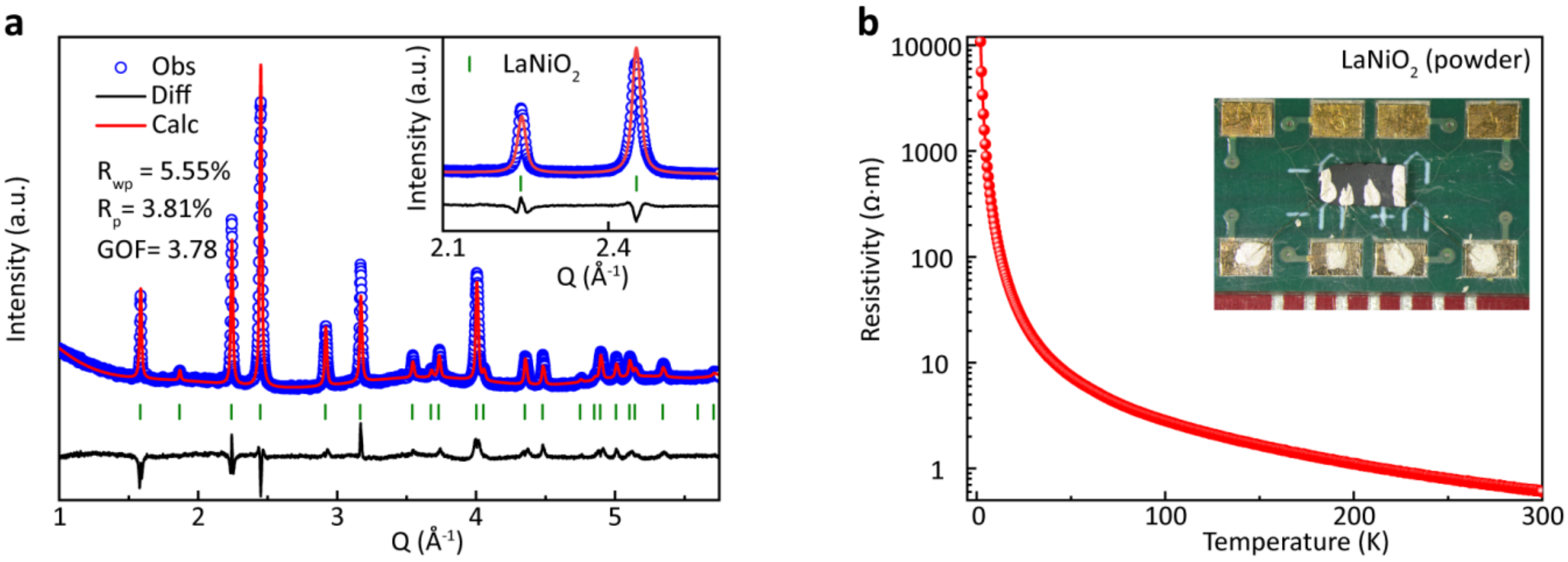

**Extended Data Figure 2.** Topotactic reduction and characterization of $LaNiO_2$ polycrystalline powders. **a.** Rietveld refinements on powder X-ray diffraction data of $LaNiO_2$ polycrystalline powders. The inset shows an enlarged view in the range of $Q$ = 2.1-2.6 $Å^{-1}$. **b.** Temperature-dependent resistivity of $LaNiO_2$ polycrystalline pellets at ambient pressure. The inset shows the contacts using the standard four-probe method.

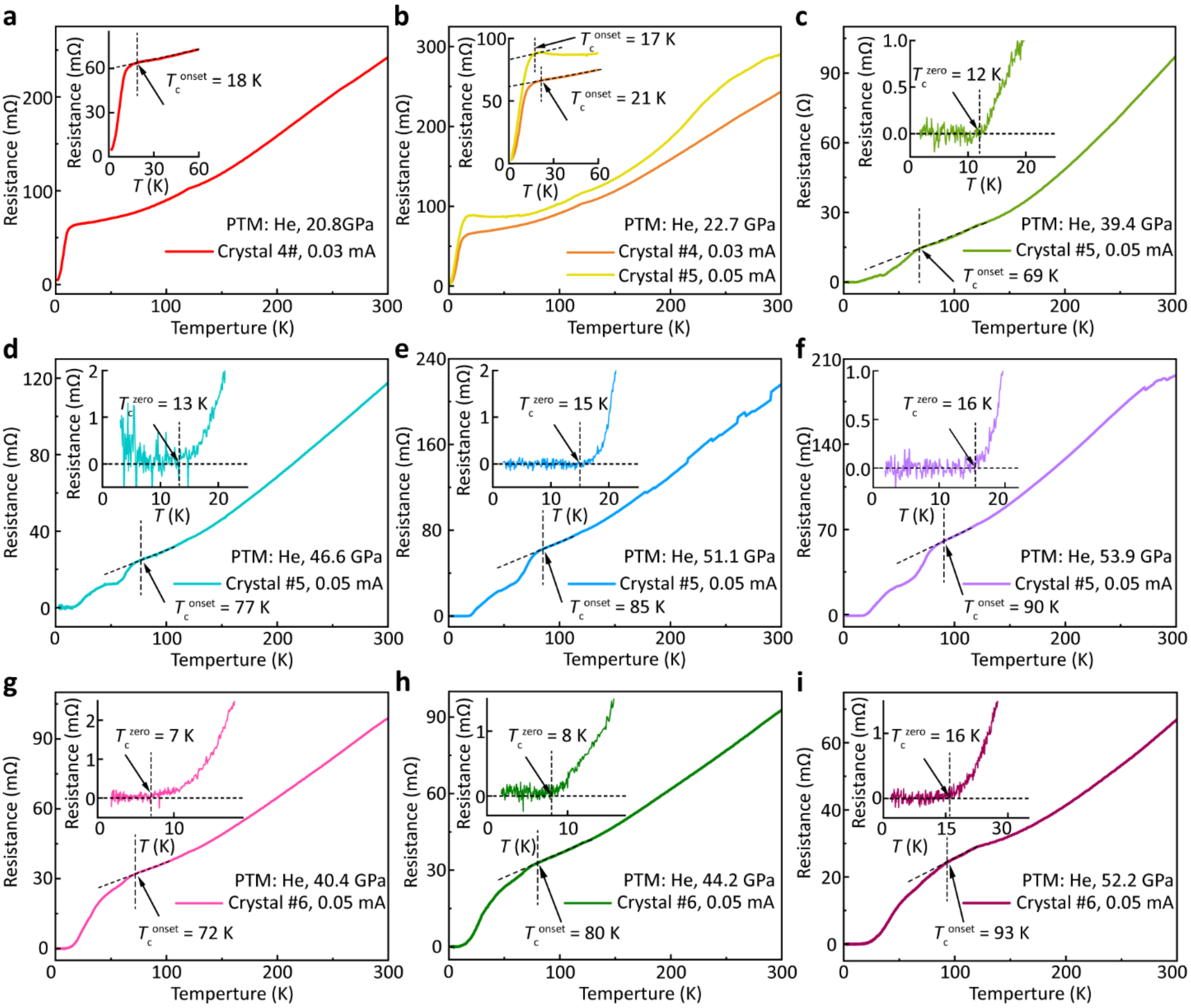

**Extended Data Figure 3.** Electrical transport measurements of $LaNiO_2$ crystals under high pressure. **a.** Temperature dependent resistance of Crystal #4 under a pressure of 20.8 GPa. The inset shows the onset of superconducting transition $T_c^{onset}$ =18 K. **b.** Temperature dependent resistance of Crystal #4 and #5 under a pressure of 22.7 GPa. The insets show $T_c^{onset}$ = 21 K (Crystal #4) and 17 K (Crystal #5). **c-f.** Temperature dependent resistance of Crystal #5 at 39.4, 46.6, 51.1, and 53.9 GPa. **g-i.** Temperature dependent resistance of Crystal #6 at 40.4, 44.2, and 52.2 GPa. The insets show the zoom in of zero resistance.

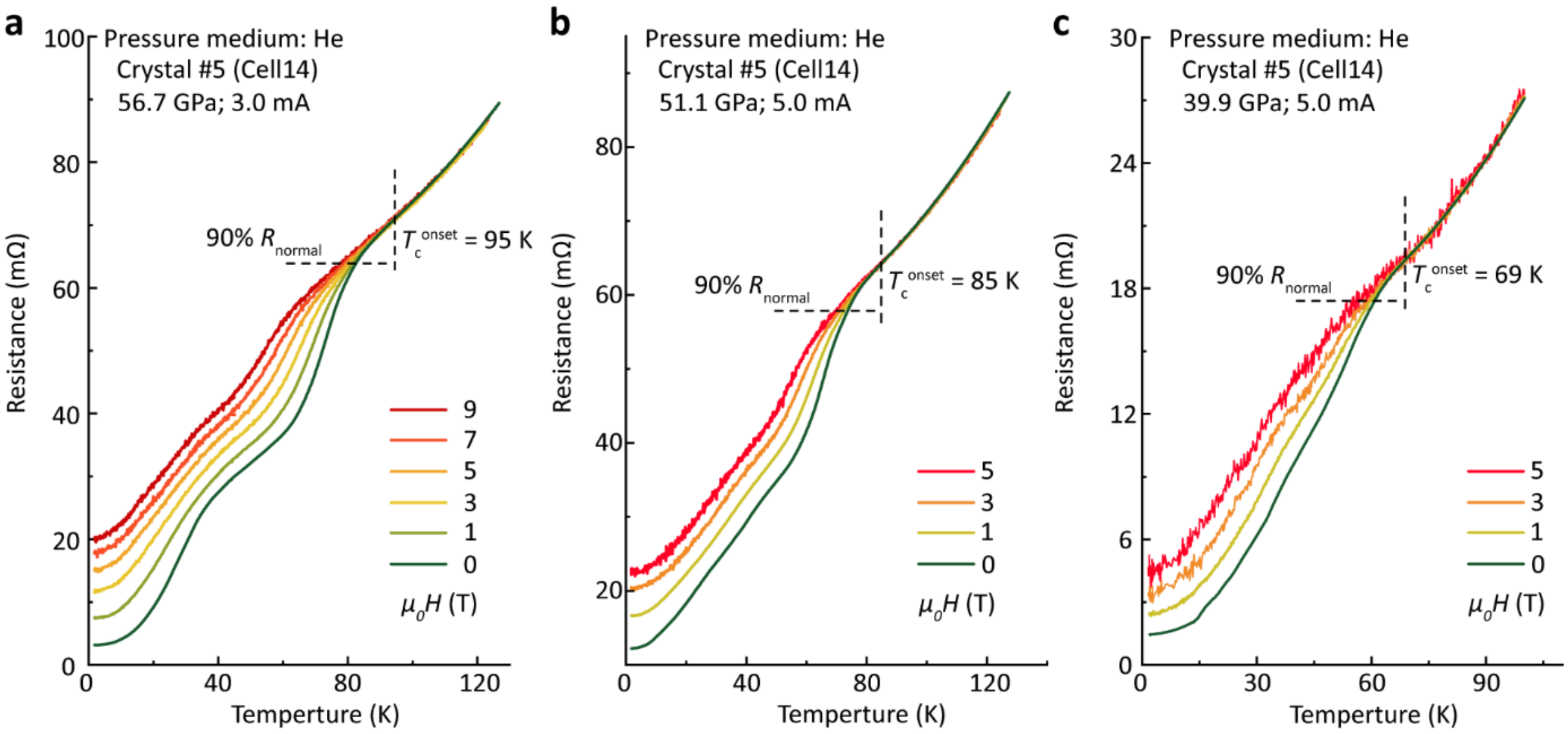

**Extended Data Figure 4.** Field effect on the resistance of Crystal #5 at high pressures. **a.** 56.7 GPa. **b.** 51.1 GPa. **c.** 39.9 GPa.

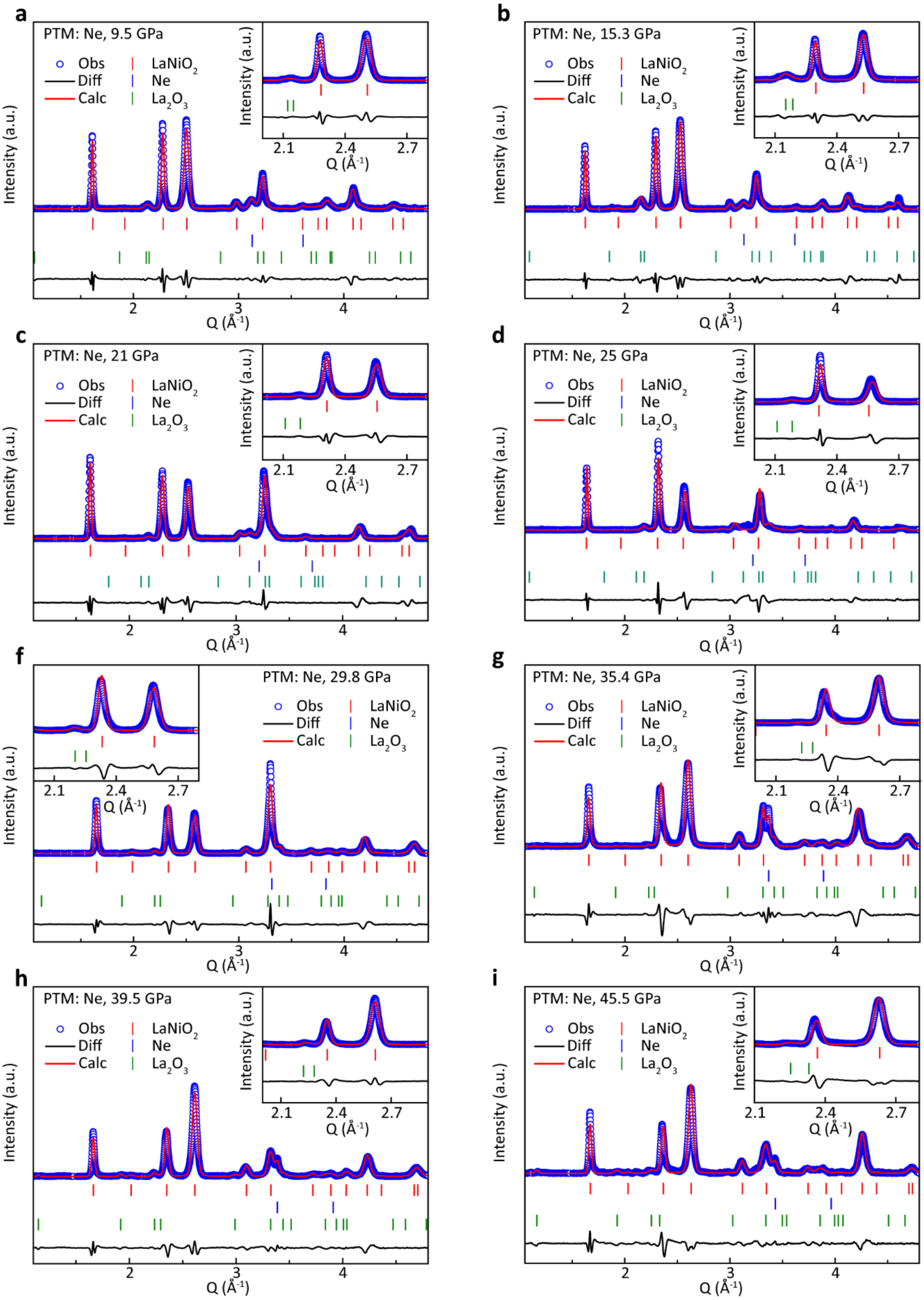

**Extended Data Figure 5.** LeBail fit of synchrotron X-ray powder diffraction patterns of pulverized $LaNiO_2$ crystals at various pressures.